\documentclass[aps,prb,reprint,floatfix,amsmath,amssymb,amsfonts,citeautoscript]{revtex4-2}
\usepackage{hyperref}
\hypersetup{colorlinks=true,allcolors=blue}
\usepackage[all]{hypcap}
\usepackage{graphicx}
\usepackage{orcidlink}

\begin{document}
\author{Mrinmoyee Saha\orcidlink{0009-0007-9035-3289}}
\affiliation{Department of Applied Physics, Aalto University, 00076 Aalto, Finland}

\author{Om Gupta\orcidlink{0009-0002-1676-9917}}
\affiliation{Department of Applied Physics, Aalto University, 00076 Aalto, Finland}

\author{Riya Baruah\orcidlink{0009-0003-0594-9178}}
\affiliation{Department of Applied Physics, Aalto University, 00076 Aalto, Finland}

\author{Pedro Portugal\orcidlink{0009-0009-5151-4400}}
\affiliation{Department of Applied Physics, Aalto University, 00076 Aalto, Finland}

\author{Christian Flindt\orcidlink{0000-0002-7223-8400}}
\affiliation{Department of Applied Physics, Aalto University, 00076 Aalto, Finland}

\title{Negative electric currents in quantum dots driven by short voltage pulses}
\date{\today}

\begin{abstract}
Ultrashort voltage pulses are opening an unexplored frontier in quantum transport, providing opportunities to explore transient phenomena that have no counterpart in slowly driven conductors. Recently, numerical simulations have shown that the electric current in a quantum dot can turn negative in response to a short voltage pulse. Here, we develop an analytic theory of this surprising phenomenon, showing that the negative currents are rooted in interferences between scattering paths that differ by the time electrons reside on the quantum dot. We find analytic expressions for the electric current and the transferred charge, which are suppressed as the temperature is increased. We use Wigner functions to visualize the electrons and holes that are transmitted through the quantum dot, and we also calculate the time-dependent heat current and the transferred heat, which remains positive. Finally, we employ hierarchical equations of motion (HEOM) to calculate the time-dependent electric current through the quantum dot with onsite interactions, and we find that interactions do not necessarily destroy the negative currents. Our results show how interference can influence transient quantum transport with predictions that may be realized in future experiments.
\end{abstract}
\maketitle

\section{Introduction}

The development of fast single-electron sources has opened new possibilities for investigating quantum transport at the level of individual electronic excitations~\cite{Bocquillon:2014,Bauerle:2018}. Early experiments demonstrated the controlled emission of single electrons from driven quantum dots into ballistic conductors \cite{feve2007}, providing an electronic analog of single-photon sources in quantum optics. Subsequent advances in mesoscopic capacitors \cite{Bocquillon:2013}, single-electron pumps \cite{blumenthal2007,Pekola:2013,Zanten:2016}, and voltage-driven sources \cite{Dubois:2013,Jullien:2014,Assouline:2023,Chakraborti2025} have enabled increasingly precise control over the emission time, energy, and quantum state of individual electrons. In particular, the development of Lorentzian voltage pulses, which generate minimal electronic excitations known as levitons \cite{Levitov1996,Ivanov1997,Keeling:2006}, has established a versatile approach for injecting coherent single-electron wave packets into quantum conductors. Together, these developments have given rise to the field of electron quantum optics, where quantum interference, coherence, and correlations can be explored using individual electronic excitations in solid-state devices.

An important direction in this field is the generation of increasingly shorter voltage pulses~\cite{Roussely2018,Georgiou2020,Aluffi2023,Ouacel2025,Vasselon2026}. Whereas conventional single-electron sources typically operate on nanosecond or longer timescales, advances in high-frequency electronics and pulse generation are making it possible to explore substantially faster driving protocols, approaching the picosecond regime. Such ultrashort pulses provide access to a dynamical regime in which the characteristic timescale of the drive becomes comparable to or shorter than the intrinsic timescales of a quantum conductor~\cite{Gaury2014b,Kloss2021,Edlbauer2022,Ridley2022,Tuovinen2023,Waintal2026}. In this regime, the electronic response can no longer be understood in terms of an instantaneous or adiabatic current-voltage relation. Instead, the finite propagation and dwell times of electrons, together with quantum coherence, become essential ingredients in determining the transient transport properties. Ultrashort voltage pulses thus offer a route to exploring genuinely dynamical quantum transport phenomena that have no direct counterpart in slowly driven conductors.

\begin{figure}[b!]
    \centering
\includegraphics[width = \columnwidth]{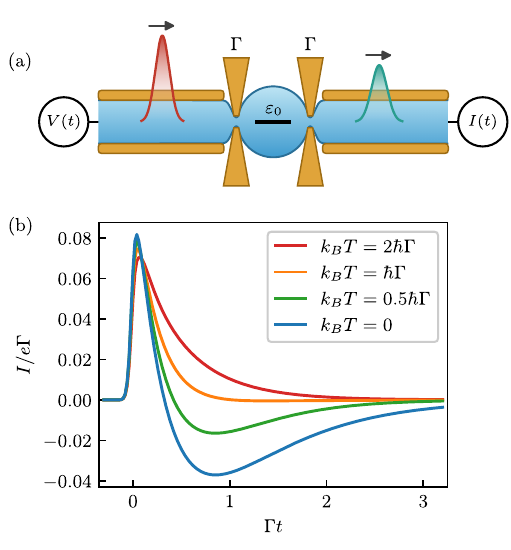}
\caption{Negative current in a quantum dot. (a) The quantum dot is coupled with tunneling rate $\Gamma$ to left and right electrodes with chemical potential~$\mu$ and temperature~$T$. A voltage pulse $V(t)$ is applied to the left electrode, and the current $I(t)$ is measured in the right electrode. (b)~The transmitted current $I(t)$ for a Gaussian voltage pulse with charge $\bar n =0.75$ and pulse width $\Gamma\tau=0.1$. At low temperatures, the current becomes negative despite the voltage being  positive.}
\label{fig:setup}
\end{figure}

The importance of quantum interference in this regime was demonstrated by Gaury and Waintal, who used numerical simulations to show that ultrashort voltage pulses can generate negative transient currents in electronic Fabry–Pérot interferometers~\cite{Gaury2014a}. These results established that ultrafast driving can produce striking transport signatures in quantum-coherent electronic conductors. More recently, we developed an analytic theory of the time-dependent current in electronic Fabry–Pérot interferometers, providing insights into how negative currents are caused by interference between scattering paths involving different numbers of round trips inside the cavity~\cite{Saha:2025}. We also found that the negative currents are washed away as the temperature is increased.  

An interesting question is whether these phenomena can also occur in simpler confined quantum systems, such as quantum dots. Quantum dots provide a natural setting for investigating this problem, as their discrete energy levels and finite tunnel coupling give rise to a characteristic dwell time for transmitted electrons. Recently, Kloss and Waintal used numerical simulations to show that ultrashort voltage pulses indeed can generate negative transient currents in quantum dots, and that the transferred charge may oscillate as a function of the injected charge and even turn negative~\cite{Kloss:2025}. Subsequently, it has been shown that such dynamic charge oscillations can arise quite generally in quantum conductors with a sublinear current–voltage characteristic~\cite{Mazzella2026}. The phenomenon can even persist in strongly correlated systems, such as fractional quantum Hall conductors~\cite{Mazzella2026}. 

The purpose of the present work is to develop an analytical understanding of the negative currents in quantum dots and investigate their physical origin and robustness. Figure~\ref{fig:setup}(a) shows the setup, consisting of a single-level quantum dot coupled to two electrodes. A short voltage pulse is applied to the left electrode, driving electrons through the quantum dot, while the resulting current is measured in the right electrode. Figure~\ref{fig:setup}(b) illustrates the surprising response of the system: despite the positive voltage pulse, the transmitted current can become negative. As we show, this counterintuitive behavior originates from quantum interference between scattering amplitudes associated with different times spent by electrons on the quantum dot. The effect is most pronounced at low temperatures and is progressively suppressed as thermal fluctuations wash out the quantum coherence.

In the following, we develop an analytical theory of this phenomenon and derive explicit expressions for the time-dependent electric current and the charge transferred per pulse. We investigate their dependence on the pulse width, injected charge, temperature, and level position of the quantum dot. We further employ Wigner functions to visualize the electron and hole excitations before and after transmission through the quantum dot, providing a complementary picture of the interference mechanism~\cite{Ferraro2013,Ferraro2014,Roussel2021,Roussel2025}. Extending our analysis to energy transport, we derive expressions for the time-dependent heat current and the transferred heat, revealing important differences between charge and heat transport. Finally, we investigate the influence of onsite Coulomb interactions using the hierarchical equations of motion (HEOM) technique~\cite{Tanimura1989,Tanimura1990,Jin2008,Zheng2008,Zheng2009,TianChen2013,Cheng2015,Lambert2023,Lambert2026} and demonstrate that negative transient currents can persist in the presence of strong interactions.

The rest of our article is organized as follows. In Sec.~\ref{sec:FST}, we introduce the Floquet scattering theory~\cite{Moskalets_book,Kotilahti:2021}, which forms the backbone of our calculations of the time-dependent transport in the quantum dot. In Sec.~\ref{sec:elec_curr}, we provide analytic expressions for the time-dependent electric current in the right lead, and we show how the negative electric currents are washed away by an increasing temperature. In Sec.~\ref{sec:trans_charge}, we consider the charge that has been transferred through the quantum dot, and we find that it oscillates as a function of the injected charge, also at finite temperatures. In Sec.~\ref{sec:wigner}, we visualize the injected charge pulses, before and after the quantum dot, using Wigner functions in order to analyze the electron and hole content~\cite{Ferraro2013,Ferraro2014,Roussel2021,Roussel2025}. In Sec.~\ref{sec:heat_current}, we turn to the time-dependent heat current and find that the transferred heat is always positive, unlike the transferred charge. Finally, in Sec.~\ref{sec:Int}, we investigate the influence of interactions on the quantum dot using hierarchical equations of motion (HEOM)~\cite{Tanimura1989,Tanimura1990,Jin2008,Zheng2008,Zheng2009,TianChen2013,Cheng2015,Lambert2023,Lambert2026}, and we find that interactions do not necessarily destroy the negative currents. In Sec.~\ref{sec:conc}, we present the conclusions of our work together with an outlook on possible directions for future work.

\section{Floquet scattering theory}
\label{sec:FST}
We consider the setup in Fig.~\ref{fig:setup}(a). To calculate the transport properties using Floquet scattering theory, we need the transmission amplitude of the quantum dot, which consists of two tunneling barriers with transmission and reflection amplitudes $t_\alpha$ and $r_\alpha$, $\alpha=L,R$. The total transmission can be written as a sum over the amplitudes of all paths through the quantum~dot,
\begin{equation}
\begin{split}
t(E)&=t_Lt_R\sum_{k=0}^{\infty}(r_Lr_R)^ke^{iE(2k+1)\tau_0/\hbar}\\
&=\frac{t_Lt_R e^{iE\tau_0/\hbar}}{1-r_Lr_R e^{iE2\tau_0/\hbar}},
\end{split}
\label{eq:tFP}
\end{equation}
where $\tau_0$ is the time it takes to travel from one barrier to the other \cite{Lesovik2011}. To simplify the discussion, we consider identical barriers, $r_L=r_R=r$, and define the rate
\begin{equation}
\Gamma =(1-r)/\tau_0.
\label{eq:Gammai}
\end{equation}
We assume that the barriers are highly reflecting, $r\rightarrow 1$, and close to each other,  $\tau_0\rightarrow 0$, while keeping $\Gamma$ fixed. Equation~\eqref{eq:tFP} then becomes the well-known Breit-Wigner expression for a single-level quantum dot,
\begin{equation}
\label{eq:tamp}
t(E)=\frac{i\Gamma}{(E-\varepsilon_0)/\hbar+i\Gamma}
=\Gamma\int_{0}^{\infty} dt e^{i[(E-\varepsilon_0)/\hbar+i\Gamma] t},
\end{equation}
where we have included the level position of the quantum dot, $\varepsilon_0$, with respect to the Fermi level of the electrodes.

Equation~(\ref{eq:tFP}) is the transmission amplitude for a Fabry-Pérot interferometer, where the time spent by an electron inside the interferometer is discrete and set by the number of trips between the barriers according to the exponents $(2k+1)\tau_0$ in the sum. By contrast, the time spent inside the quantum dot is continuous and exponentially distributed according to the integrand in Eq.~(\ref{eq:tamp}).

Next, we consider the electrodes that are coupled to the quantum dot. Without an applied voltage, the left and right electrodes are characterized by the Fermi functions, $f_\alpha(E)$, $\alpha=L,R$. We then apply a time-dependent voltage to the left electrode with period $\mathcal{T}$, 
\begin{equation}
    V(t)=V(t+\mathcal{T}).
\end{equation}
Equilibrium electrons in the left electrode now pick up an additional scattering phase due to the voltage,
\begin{equation}
  \phi(t)
    =
    \frac{e}{\hbar}\int_{-\infty}^{t} dt' V(t'),
    \label{eq:phiphase}
\end{equation}
which we can express in a Fourier series as
\begin{equation}
    \mathcal J(t)=\exp\{-i \phi(t)\}=\sum_{n=-\infty}^{\infty}\mathcal J_n e^{-i n\Omega t},
    \label{eq:scatphase}
\end{equation}
where $\Omega=2\pi/\mathcal{T}$ is the frequency of the drive~\footnote{The phase may not be periodic in $\mathcal{T}$, if the voltage has a constant part, $V(t)=V_{\mathrm{dc}}+V_{\mathrm{ac}}(t)$. The constant voltage $V_{\mathrm{dc}}$ should then be included in the Fermi function of the left electrode, while the phase should be defined with only $V_{\mathrm{ac}}(t)$ inserted. However, in our final results, the two terms can again be combined into the total voltage.}. 

The Fourier components,
\begin{equation}
\mathcal J_n=\int_0^{\mathcal{T}}\frac{dt}{\mathcal{T}} \mathcal J(t) e^{i n\Omega t},
\end{equation}
are the probability amplitudes for an equilibrium electron in the left electrode to change its energy from $E$ to
\begin{equation}
E_n=E+n\hbar\Omega
\end{equation}
by exchanging $n$ modulation quanta of size $\hbar\Omega$ with the voltage drive, where $n$ can be both positive and negative. For a pulse with injected charge $\bar n$, the constant part of the voltage is included in the Fermi function of the left electrode, so that effectively $E_n = E + (n+\bar n)\hbar \Omega$.

The voltage pulses are applied far from the quantum dot, such that the Floquet scattering matrix factorizes as
\begin{equation}\label{eq:Floquetsmatrix}
    S_n (E)= \mathcal J_nt(E_n) .
\end{equation}
Equation~\eqref{eq:Floquetsmatrix} is the probability amplitude for a process, where an electron changes its energy from $E$ to $E_n$, and the excited electron is transmitted through the quantum dot and then reaches the right electrode. 

With the Floquet scattering matrix at hand, we can calculate various transport observables such as the electric current and the heat current. The time-dependent electric current reads~\cite{Moskalets_book}
\begin{equation}\label{eq:accurrentgen}
     I(t)=\frac{e}{h}\int_{-\infty}^{\infty}dE\sum_{m,n}S^{\ast}_n(E) S_m(E) F_n(E)e^{i\Omega t(n-m)},
\end{equation}
where the transport window
\begin{equation}
   F_n(E)=[f_L(E)-f_R(E_n)] 
   \label{eq:trans_Wind}
\end{equation}
is given by the difference between the Fermi functions of the  electrodes. Measuring energies from the chemical potential and assuming a wide band allowed us to take the lower limit of the energy integral to minus infinity. The transferred charge after a period of the drive can be expressed as
\begin{equation}\label{eq:dcchargegeneral}
    N=\int_0^\mathcal{T}dt I(t)/e=\int_{-\infty}^{\infty} \frac{dE}{\hbar\Omega} \sum_n |S_n(E)|^2 F_n(E), 
\end{equation}
where we have used that only the terms with $m=n$ contribute to the period-averaged electric current.

For the time-dependent heat current, we have~\cite{Moskalets_book}
\begin{equation}\label{eq:acheatgeneral}
    J(t)=\int_{-\infty}^{\infty} \frac{dE}{h} \sum_{n,m} E_{\frac{m+n}{2}} S_n^{\ast}(E) S_m(E)F_{\frac{m+n}{2}}(E)e^{i(n-m)\Omega t},
\end{equation}
and for the period-averaged transferred heat, we find
\begin{equation}\label{eq:dcheatgeneral}
     Q=\int_0^\mathcal{T}dt J(t)=\int_{-\infty}^{\infty} \frac{dE}{\hbar\Omega} \sum_{n}  E_{n} |S_n(E)|^2F_{n}(E).
\end{equation}

\section{Electric current}
\label{sec:elec_curr}
We are now ready to evaluate the electric current that runs in the right electrode in response to the time-dependent voltage applied to the left electrode. To this end, we insert the Floquet scattering matrix in Eq.~(\ref{eq:Floquetsmatrix}) into Eq.~\eqref{eq:accurrentgen} for the electric current, which becomes
\begin{equation}
\begin{split}    
     I(t)&=\frac{\Gamma ^2 e}{h}\int_{0}^{\infty} dt_1\int_{0}^{\infty} dt_2\sum_{m,n}e^{i\Omega t(n-m)}\mathcal J^{\ast}_n \mathcal J_m\\ &
     \times\int_{-\infty}^{\infty}dE F_n(E) e^{-i[(E_n-\varepsilon_0)/\hbar-i\Gamma] t_1}  e^{i[(E_m-\varepsilon_0)/\hbar+i\Gamma] t_2}.
\end{split}
\end{equation}
We then perform the integral over energy by using that
\begin{equation}\label{eq:fermifouriertrans}
    \chi (x) \equiv \frac{ix}{\pi}\int_{-\infty}^{\infty} dy \frac{ e^{ixy/\pi}}{1+e^y}=\frac{x}{\sinh(x)}
\end{equation}
with $x\rightarrow x+i 0^+$ to ensure convergence, and we find
\begin{equation}\label{eq:qdcurrent1}
\begin{split}    
    I(t)
    = &e \Gamma^2 \int_{0}^{\infty}\int_{0}^{\infty}dt_1 dt_2 e^{-\Gamma(t_1+t_2)}e^{i\varepsilon_0 (t_1-t_2)/\hbar}\\
    &\times \chi((t_1-t_2)/\tau_\beta) G^{(1)}(t- t_1,t- t_2),
    \end{split}
\end{equation}
where we have introduced the thermal time scale,
\begin{equation}
\tau_\beta=\hbar/\pi k_BT,
\end{equation}
where $T$ is the electronic temperature. We have also introduced the difference between the first-order coherence function with and without the applied voltage,
\begin{equation}
\begin{split}
    G^{(1)} (t_1, t_2)=& \frac{\sum_{n,m}(\mathcal J_n^{\ast}\mathcal J_m e^{i\Omega (n t_1 -m t_2)})-1}{2\pi i (t_1-t_2)}\\
    =& \frac{e^{-i{e} \int_{t_1}^{t_2}V(t')dt'/\hbar}-1}{2\pi i(t_1-t_2)}.
\end{split}
\label{eq:G1exc}
\end{equation}
To reach the second line, we recognized the sums as the Fourier expansions of the scattering phases in Eq.~(\ref{eq:scatphase}).
Equation~\eqref{eq:qdcurrent1} encodes both the effect of the voltage, through the excess correlation function, $G^{(1)} (t_1, t_2)$, and the effect of the temperature through the function~$\chi(x)$.

\begin{figure}[!t]
    \centering
\includegraphics[width = \columnwidth]{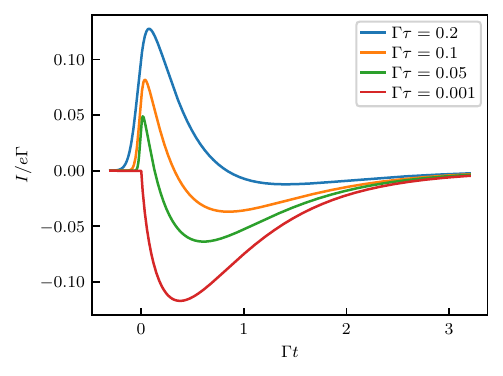}
\caption{Negative electric current for a Gaussian voltage pulse. The time-dependent electric current at zero temperature for a Gaussian voltage pulse with $\bar{n}=0.75$ and different widths. The results agree well with the simulations in Ref.~\cite{Kloss:2025}.}
\label{fig:diffwidthcurrent}
\end{figure}

By a change of variables, we arrive at the expression
\begin{equation}
\begin{split}
    I(t)
    =& e  \Gamma^2 \int_{0}^{\infty}d t_1 e^{- 2\Gamma t_1}\mathcal{F}(t-t_1,t_1),
\end{split}
\label{eq:currentexpression}
\end{equation}
where we have defined the function
\begin{equation}\label{eq:Ftau}
\mathcal{F}(t_1,t_2)=\int_{-2t_2}^{2t_2} du e^{i\varepsilon_0 u/\hbar}G_{\beta}^{(1)}(t_1-u/2,t_1+u/2)
\end{equation}
where we have now introduced a first-order coherence function that includes the effects of a finite temperature,
\begin{equation}
G^{(1)}_{\beta}(t_1, t_2)=\chi((t_2-t_1)/\tau_\beta)G^{(1)}(t_1,t_2).
\label{eq:G1excT}
\end{equation}
These expressions form the basis for our calculations of the electric current. Although the voltage is periodic, we may consider a period that is arbitrarily long and thus evaluate the current in response to just a single pulse. 

Below, we consider the electric current due to a Gaussian voltage pulse of the form
\begin{equation}\label{eq:gaussian}
   V(t)=V_0 e^{-t^2/\sigma^2},
\end{equation}
where the width of the pulse,
\begin{equation}
\sigma=\frac{\tau}{2\sqrt{\ln 2}},
\end{equation}
is determined by $\tau$, and the amplitude
\begin{equation}
V_0= \frac{4\hbar \sqrt{\pi\ln 2}}{e\tau}\bar n
\end{equation}
contains the average charge emitted by the pulse,
\begin{equation}
    \bar n =\frac{e}{h}\int dt V(t).
\end{equation}
We consider here a Gaussian voltage pulse to connect with the numerical simulations of Ref.~\cite{Kloss:2025}. However, one can also treat other types of voltage pulses.

In Fig.~\ref{fig:setup}(b), we show the time-dependent electric current in the right electrode after the quantum dot. Initially, the current increases as the voltage pulse is applied. However, at low temperatures, the electric current eventually turns negative. As the temperature is increased, the negative currents gradually go away. In Fig.~\ref{fig:diffwidthcurrent}, we investigate the influence of the pulse width. For wide pulses, the electric current remains positive. However, as the width is decreased, the electric current starts to become negative, even if the applied voltage is always positive. As such, the negative currents are a high-frequency effect, since they only occur for narrow pulses. 

It is instructive to consider very short pulses, 
\begin{equation}
\label{eq:deltapulse}
    V(t)=\frac{h }{e} \bar n \delta(t).
\end{equation}
At zero temperature, $T=0$, and on resonance, $\varepsilon_0 =0$, Eq.~\eqref{eq:Ftau} then reduces to the simple expression
\begin{equation}\label{eq:Ftaushort}
\begin{split}
    \mathcal F(t_1,t_2)=\frac{\sin (2\pi \bar n)}{\pi}\Theta(t_2-|t_1|)
\ln\left(t_2/|t_1|\right),
\end{split}
\end{equation}
and the time-dependent electric current becomes
\begin{widetext}
\begin{equation}\label{eq:shortpulseI(t)zero}
    I(t)=\frac{e\Gamma}{2\pi}\sin (2\pi \bar n) \Theta (t) \left[ 2e^{-2\Gamma t}\mathrm{Shi}(\Gamma t) + (1-e^{-2\Gamma t})\mathrm{E}_1(\Gamma t) \right],  
\end{equation}
where $\mathrm{Shi}(x)=\int_0^x du \sinh(u)/u$ is the hyperbolic sine integral, and $\mathrm{E}_1(x)=\int_x^\infty du e^{-u}/u$ is the exponential integral. 
The sign of the current is then fully determined by the injected charge, $\bar n$, since the terms in the brackets are positive. 

At finite temperature and arbitrary level position, the time-dependent electric current reads
\begin{equation}\label{eq:Ifinitetemp}
    \begin{split}
       I(t)= \frac{e \Gamma  }{\pi}&\sin (\pi \bar n) \Theta (t)\Big[ 2e^{-2\Gamma t}\int_0^{t}d u \chi(u/\tau_\beta)\cos(\varepsilon_0u/\hbar-\pi \bar n)\sinh(\Gamma u)/u
\\
&+\big(1-e^{-2\Gamma t}\big)\int_t^{\infty}d u \chi(u/\tau_\beta)
\cos (\varepsilon_0u/\hbar-\pi \bar n)
e^{-\Gamma u}/u\Big].
    \end{split}
\end{equation}  
\end{widetext}

\begin{figure}[!t]
    \centering
\includegraphics[width = \columnwidth]{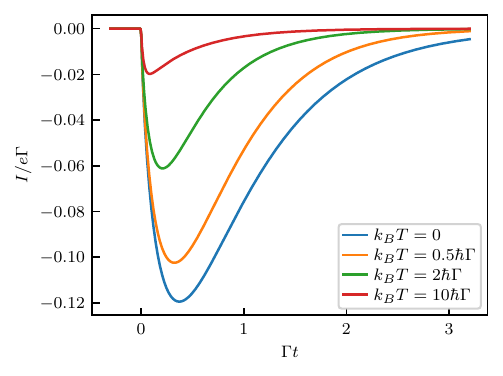}
\caption{Negative electric currents at finite temperatures. Electric current for a short voltage pulse with $\bar n=0.75$ at different temperatures. The negative currents are reduced by an increasing temperature.}
\label{fig:difftempshortpulsecurrent}
\end{figure}

Physically, the negative currents originate from quantum interference between different scattering paths through the quantum dot. These paths differ both in the time an electron spends on the dot and in its incoming energy, which is shifted through the exchange of energy quanta with the applied voltage. As the voltage pulse becomes narrower, an increasing number of Floquet sidebands acquire appreciable weight, opening up additional scattering paths that can interfere. In particular, contributions associated with positive and negative incoming energies enter the current with opposite signs and interfere. The relative weights of these contributions therefore determine the sign of the resulting current.

In Fig.~\ref{fig:difftempshortpulsecurrent}, we investigate the temperature dependence of the time-dependent electric current. At low temperatures, the current exhibits pronounced negative excursions, reflecting the strong quantum interference between different scattering paths. As the temperature increases, the magnitude of the negative current is progressively reduced, and the current eventually vanishes. This suppression can be understood in terms of thermal averaging over incoming electron energies, which washes out the interference responsible for the negative current.

\begin{figure}[!t]
    \centering
\includegraphics[width = \columnwidth]{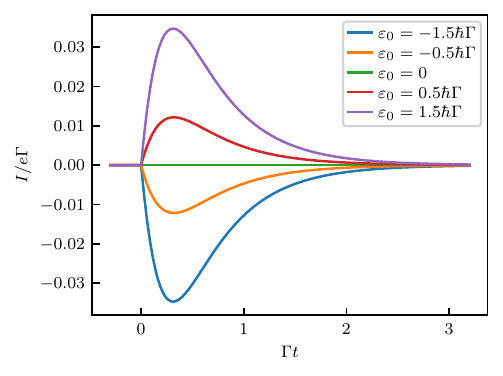}
\caption{Electric current for different level positions. Electric current for a short voltage pulse with $\bar n=0.5$ and different level positions. The temperature is $k_B T=2\hbar\Gamma$. The sign of the current depends on the position of the quantum dot level.}
\label{fig:diffepsilonshortpulsecurrent}
\end{figure}

In Fig.~\ref{fig:diffepsilonshortpulsecurrent}, we consider the dependence of the current on the level position of the quantum dot relative to the Fermi energy. When the quantum dot is on resonance, the current can become negative, with its sign and magnitude depending on the injected charge. Detuning the level of the quantum dot away from the Fermi energy modifies the relative contributions of excitations with positive and negative energy, thereby changing the resulting current response. This illustrates how the interference mechanism underlying the negative current can be controlled by tuning the energy level of the quantum dot.

\section{Transferred charge}
\label{sec:trans_charge} 

Next, we consider the charge that is transferred through the quantum dot by a voltage pulse. To this end, we insert the Floquet scattering matrix in Eq.~\eqref{eq:Floquetsmatrix} into Eq.~\eqref{eq:dcchargegeneral}, which then becomes
\begin{equation}
 N=\frac{ \Gamma^2}{\hbar\Omega} \sum_{n=-\infty}^\infty |\mathcal{J}_n|^2  \int_{-\infty}^{\infty} dE \frac{F_n (E)}{(E_n-\varepsilon_0)^2/\hbar^2+\Gamma^2}.
\end{equation}
The integral can be evaluated using contour integration, 
\begin{equation}
\label{eq:Qdigamma}
\begin{split}
    N=&\frac{\Gamma}{\Omega}\sum_{n=-\infty}^\infty|\mathcal J_n|^2\,
    \operatorname{Im}\big[
\psi\left(1/2+(\Gamma+i\varepsilon_0/\hbar)\tau_\beta/2\right)
    \\
    &-\psi\!\left(1/2+(\Gamma+i(\varepsilon_0/\hbar-(\bar n+n)\Omega))\tau_\beta/2\right)\big],
\end{split}
\end{equation}
where the digamma function is defined as
\begin{equation}\label{eq:digammadef}
    \psi(x)=-\gamma_0+\sum_{l= 0}^\infty\left((l+1)^{-1}-(l+x)^{-1}\right).
\end{equation}
and $\gamma_0\simeq 0.577$ is Euler's constant. 

We now consider the short pulse in Eq.~\eqref{eq:deltapulse} with
\begin{equation}\label{eq:Jn}
   \mathcal J_n=(-1)^n\frac{\sin(\pi(\bar n+n))}{\pi (\bar n+n)},
\end{equation}
up to an $n$-independent global phase. For integer values of $\bar n$, the expression reduces to
\begin{equation}
  \mathcal  J_n=(-1)^n\delta_{n,-\bar n},\,\, \bar n\,\,\mathrm{integer}.
\end{equation}
We also introduce the shifted level widths,
\begin{equation}\label{eq:Gk}
\Gamma_k=\Gamma+\omega_k,
\end{equation}
where the fermionic Matsubara frequencies, 
\begin{equation}
    \omega_k= (2k+1)/\tau_\beta,
\end{equation}
are poles of the Fermi function. 

Taking first the level position to be $\varepsilon_0=0$, we find 
\begin{equation}\label{eq:Qsum}
N=\frac{2 \Gamma \sin^2(\pi \bar n)}{\pi^2 \tau_\beta}
\sum_{k=0}^{\infty}\sum_{n=-\infty}^{\infty}\!
\frac{1}{(n+\bar n)\left[\Gamma_k^{2}+(n+\bar n)^{2}\Omega^{2}\right]}
\end{equation}
Carrying out the summation over $n$, we get
\begin{equation}\label{eq:Qfiniteresonance}
N=\frac{\Gamma\sin(2\pi \bar n)}{\pi\tau_\beta}
\sum_{k=0}^\infty\frac{1}{ \Gamma_k^{2}}
\frac{\sinh^{2}(\pi\Gamma_k/\Omega)}
{\sinh^{2}\big(\pi\Gamma_k/\Omega\big)+\sin^{2}(\pi \bar n)},
\end{equation}
whose sign again is fully determined by the injected charge, $\bar n$, since the terms in the sum are all positive.

With an arbitrary level position, we find
\begin{equation}\label{eq:Qdetuned}
N= \frac{2\Gamma}{\pi\tau_\beta\Omega^2}\sin^{2}(\pi \bar n)
\mathrm{Re}\{\Sigma\},
\end{equation}
having defined  the sum
\begin{equation}
\label{eq:Ssum}
\Sigma =\sum_{k=0}^\infty[\cot(\pi(\bar{n}-z_k))-\cot(\pi \bar{n})]/z_k^{2},
\end{equation}
containing the terms
\begin{equation}
z_k=(\varepsilon_0/\hbar+i\Gamma_k)/\Omega.
\end{equation}
As the temperature tends to zero, the Matsubara frequencies become dense, and the sum becomes an integral,
\begin{equation}
\label{eq:Sint}
\Sigma \simeq\frac{\tau_\beta\Omega}{2}\int_{\frac{\Gamma}{\Omega}}^{\infty} d\nu \frac{\cot(\pi( \bar n-\varepsilon_0/\hbar\Omega-i \nu))-\cot(\pi  \bar n)}{(\varepsilon_0/\hbar\Omega+i\nu)^{2}},
\end{equation}
and we then have
\begin{equation}
\label{eq:Qzerotempintegral}
\begin{split}
        N&=\frac{\Gamma }{\pi\Omega} \sin^2(\pi \bar n) \mathrm{Re} \{\Sigma\}.
        \end{split}
\end{equation}
Assuming that the period of the voltage is much longer than the inverse tunneling rate, we have $\nu\geq \Gamma/\Omega\gg 1$,
\begin{equation}
    \cot(\pi(\bar n-\varepsilon_0/\hbar\Omega-i \nu))\simeq i + O(e^{-2\pi\nu}),
\end{equation}
and we then recover the result of Ref.~\cite{Kloss:2025},
\begin{equation}
    N=\frac{1}{2\pi}\frac{\sin (2\pi \bar n)+(\varepsilon_0/\hbar\Gamma)(1-\cos (2\pi \bar n))}{1+(\varepsilon_0/\hbar\Gamma)^{2}}.
\end{equation}

\begin{figure}
    \centering
\includegraphics[width = \columnwidth]{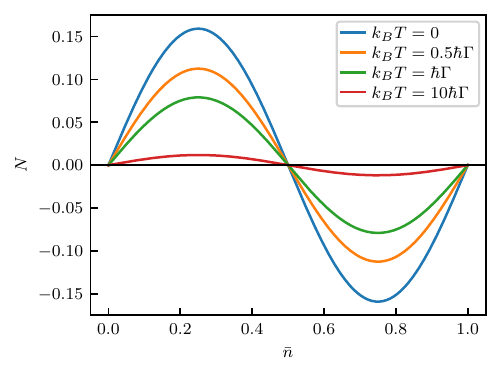}
\caption{Transferred charge for different temperatures. Transferred charge for a short voltage pulse as a function of the injected charge for different temperatures. The quantum dot level is on resonance, $\varepsilon_0=0$. }
\label{fig:difftempdccurrent}
\end{figure}

In Fig.~\ref{fig:difftempdccurrent}, we show the transferred charge as a function of the injected charge with different temperatures. The transferred charge oscillates with the injected charge, and as the temperature is increased, the transferred charge decreases, but the periodicity remains the same.

\section{Wigner function}
\label{sec:wigner}

\begin{figure*}
    \centering
    \includegraphics[width=0.98\textwidth]{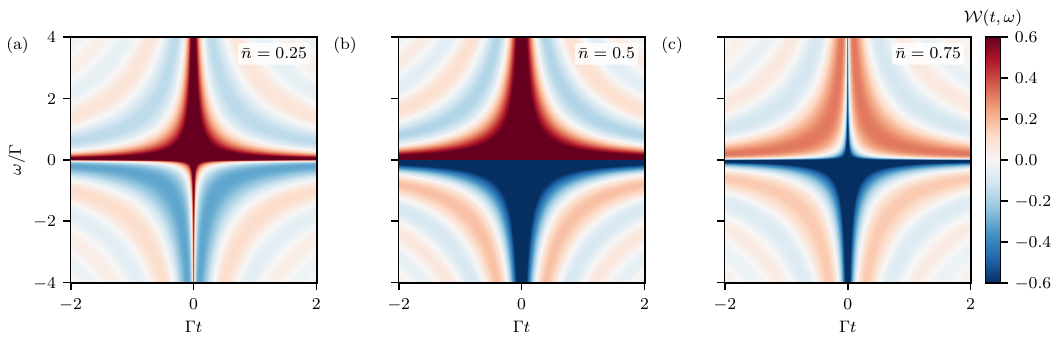}
    \caption{Wigner function before the quantum dot. The contribution from the Fermi sea has been subtracted. (a) For an injected charge of $\bar n =$ 0.25, there is an excess of electron-like excitations at the energies shown. (b) For an injected charge of $\bar n =$ 0.5, the electron and hole content is balanced. (c) For an injected charge of $\bar n =$ 0.75, hole-like excitations dominate. The injected charge is not visible at the energies shown here as it is carried by excitations at much higher energies. The temperature is zero.}
    \label{fig:wigner}
\end{figure*}

To visualize how the excitations created by a voltage pulse are distributed in time
and energy, we consider the Wigner function of the injected charges before and after the quantum dot~\cite{Ferraro2013,Ferraro2014,Roussel2021,Roussel2025}. Before the quantum dot, the injected charges have the coherence function
$G_{\beta}^{(1)}(t,t')$, and the corresponding  Wigner function reads
\begin{equation}
  \mathcal W(t,\omega)=\int_{-\infty}^{\infty}d u e^{i\omega u} G_{\beta}^{(1)}(t-u/2,t+u/2).
  \label{eq:WS}
\end{equation}
For the short voltage pulse in Eq.~\eqref{eq:deltapulse} at zero temperature, we then find the compact expression
\begin{equation}
\begin{split}
  \mathcal W(t,\omega)=&\sin^2(\pi \bar{n}) \operatorname{sgn}(\omega)[1-2\operatorname{Si}(2|\omega t|)/\pi] \\
  & -\sin(2\pi \bar{n})\operatorname{Ci}(2|\omega t|)/\pi,
  \label{eq:WSdelta}
\end{split}
\end{equation}
where $\operatorname{Ci}(x)=-\int_{x}^{\infty}du \cos u/u$ is the cosine integral, and
$\operatorname{Si}(x)=\int_0^x du \sin u/u$ is the sine integral. The first term in the expression above is odd in the frequency, and it describes the electron-hole content, with excitations above the Fermi level balanced by holes below it. The second term is even in the frequency, and it vanishes for a pulse with half an electron, which then appears to be electron-hole symmetric. However, Eq.~(\ref{eq:WSdelta}) does not hold for $t=0$, and it does not contain the total charge, which sits in a singular contribution at $t = 0$ that extends to arbitrarily high energies. For a pulse of finite width $\tau$, this contribution is smoothed out and cut off at energies of order $\hbar/\tau$. As the pulse becomes shorter, the average charge  therefore moves to ever higher energies, and for the short pulse in Eq.~(\ref{eq:deltapulse}), it is pushed to infinity.

In Fig.~\ref{fig:wigner}, we show the  Wigner function for a short voltage pulse at zero temperature. The Wigner function provides a time and frequency resolved representation of the electron and hole excitations generated by the pulse. For relatively small injected charges, the excitations above the Fermi energy carry more weight, whereas for larger injected charges, the excitations below the Fermi energy become increasingly prominent. At an intermediate injected charge, the electron and hole contributions are balanced. We also see that the Wigner function is nonzero before the voltage pulse. However, this does not imply a violation of causality, since the Wigner function at a given time involves correlations between two time arguments that may lie on opposite sides of the pulse, even when their average time is before the pulse.

The Wigner function of the transmitted electrons reads
\begin{equation}
  \begin{split}
\overline{\mathcal W}(t,\omega)&=\Gamma^2\int_0^\infty dt_1\int_0^\infty dt_2
  e^{-\Gamma(t_1+t_2)}\\
  &\times e^{-i(\omega-\varepsilon_0/\hbar)(t_1-t_2)}
  \mathcal W(t-(t_1+t_2)/2,\omega),
  \end{split}
  \label{eq:Wdot2}
\end{equation}
which makes it explicit that the transmitted excitations result from the
interference of paths that differ by the time spent on the quantum dot. Next, with a change of variables, we arrive at the relation
\begin{equation}
  \overline{\mathcal W}(t,\omega)=\int_0^\infty d uK(u,\omega)\mathcal W(t-u,\omega),
  \label{eq:Wdot}
\end{equation}
between the Wigner functions before and after the quantum dot, where the kernel
\begin{equation}
  K(t,\omega)=\frac{2\Gamma^2}{\omega-\varepsilon_0/\hbar} e^{-2\Gamma t}
  \sin(2(\omega-\varepsilon_0/\hbar)t)
\end{equation}
accounts for the influence of the quantum dot.

\begin{figure*}[t!]
  \includegraphics[width=0.98\textwidth]{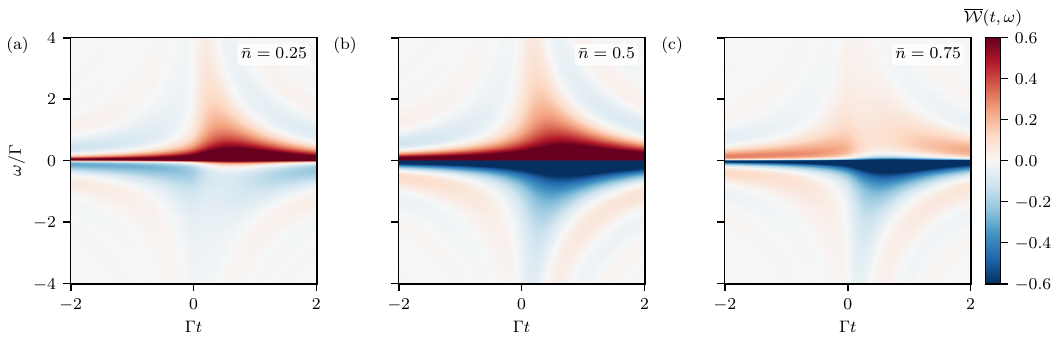}
  \caption{Wigner function after the quantum dot. The contribution from the Fermi sea has been subtracted. We show the Wigner function for a short voltage pulse at zero temperature and different values of the injected charge, $\bar n$. The figure shows how the excitations created by a short voltage pulse are transmitted through a quantum dot on resonance,  $\varepsilon_0=0$. }
  \label{fig:wignerdot}
\end{figure*}

In Fig.~\ref{fig:wignerdot}, we show the  Wigner function after transmission through the quantum dot for the same voltage pulses as in Fig.~\ref{fig:wigner}. The transmitted excitations appear with a characteristic delay set by the finite time electrons spend on the quantum dot. The transmission through the quantum dot modifies the time and frequency resolved distribution of electron and hole excitations, while retaining the overall trend observed before the quantum dot. For pulses with a relatively small injected charge, electron excitations carry more weight, giving rise to a positive electric current. As the injected charge increases, the hole contribution becomes more prominent, eventually dominating and giving rise to a negative current. At an intermediate injected charge, the electron and hole contributions are balanced, resulting in a vanishing electric current. As such, the Wigner representation provides a complementary picture of how the resonant transmission determines the sign of the transient current.

\section{Heat transport}
\label{sec:heat_current}

We now turn to the time-dependent heat current transmitted through the quantum dot. As discussed in the previous sections, quantum interference between different scattering paths can give rise to negative electric currents, reflecting the dominance of hole-like contributions to the charge transport. The implications for heat transport, however, are less straightforward. Unlike their contributions to the electric current, electrons and holes contribute with the same sign to the energy carried relative to the Fermi level. Consequently, a negative electric current does not necessarily translate into a negative heat current. It is therefore interesting to investigate how the interference effects influence the heat transport.

To find the heat current in the right electrode, we insert the Floquet scattering matrix in Eq.~(\ref{eq:Floquetsmatrix}) into Eq.~\eqref{eq:acheatgeneral},
\begin{equation}
\begin{split}    
     J(t)=\frac{\Gamma ^2 }{h}&\int_{0}^{\infty} dt_1\int_{0}^{\infty} dt_2\sum_{m,n}e^{i\Omega t(n-m)}\mathcal J^{\ast}_n \mathcal J_m\\ &
     \times\int_{-\infty}^{\infty}dE E_{\frac{m+n}{2}} F_{\frac{m+n}{2}}(E) \\ &\times e^{-i[(E_n-\varepsilon_0)/\hbar-i\Gamma] t_1}  e^{i[(E_m-\varepsilon_0)/\hbar+i\Gamma] t_2}.
\end{split}
\end{equation}
The integral over energy can be done using that
\begin{equation}
    \gamma(x) \equiv \left(\frac{x}{\pi}\right)^2 \int_{-\infty}^{\infty} dy y \frac{ e^{ixy/\pi}}{1+e^y}=x^2 \frac{\cosh(x)}{\sinh^2(x)},
\end{equation}
with the same prescription as in Eq.~(\ref{eq:fermifouriertrans}). 
We also have
\begin{equation}
   \sum_n n\hbar\Omega \mathcal J_n e^{-in\Omega t}=i\hbar \partial_t \mathcal J(t) 
\end{equation}
and
\begin{equation}
    i\hbar[\partial_t \mathcal J(t)] \mathcal J^{\ast}(t)= e V(t),
\end{equation}
which lead us to the general expression
\begin{widetext}
\begin{equation}
J(t) = \hbar\Gamma^2 \!\!\int_0^\infty \!\!\!\! dt_1
\int_0^\infty \!\!\!\! dt_2 e^{-\Gamma(t_1+t_2)}
 \operatorname{Re}\left\{
ie^{-i\varepsilon_0\Delta t/\hbar}
\left[
\left(
\gamma(\Delta t/\tau_\beta)
-\chi(\Delta t/\tau_\beta)
\right)
\frac{G^{(1)}(\tau_1,\tau_2)}{\Delta t}
-\chi(\Delta t/\tau_\beta)
\frac{\partial G^{(1)}(\tau_1,\tau_2)}{\partial \Delta t}
\right]
\right\},
\label{eq:heatcurrentgeneral}
\end{equation}
where $\tau_1=t-t_1$, $\tau_2=t-t_2$, and $\Delta t=\tau_1-\tau_2=t_2-t_1$. The derivative is taken with respect to the time difference, \(\Delta t= t_2-t_1\), while the sum, \(t_2+t_1\), should be kept fixed. At zero temperature, we have $\chi(u/\tau_\beta)\rightarrow 1$ and $\gamma(u/\tau_\beta)\rightarrow 1$, and the expression simplifies to 
\begin{equation}
J(t) = -\hbar\Gamma^2
\int_0^\infty dt_1
\int_0^\infty dt_2 e^{-\Gamma(t_1+t_2)}
\operatorname{Re}\left\{
i e^{-i\varepsilon_0\Delta t/\hbar}
\frac{\partial G^{(1)}(\tau_1,\tau_2)}{\partial \Delta t}
\right\}.
\end{equation}
\end{widetext}

\begin{figure}[!t]
    \centering
\includegraphics[width = \columnwidth]{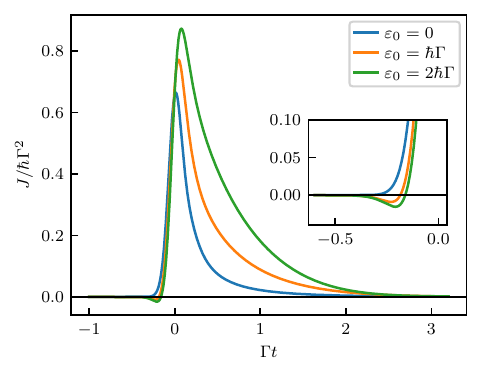}
\caption{Heat current for different level positions. For some level positions, the heat current briefly turns negative. We consider here a Gaussian voltage pulse with charge $\bar{n}=0.75$ and width $\Gamma\tau=0.3$. The temperature is zero.}
\label{fig:diffepsheatcurrent}
\end{figure}

\begin{figure}[!t]
    \centering
\includegraphics[width = \columnwidth]{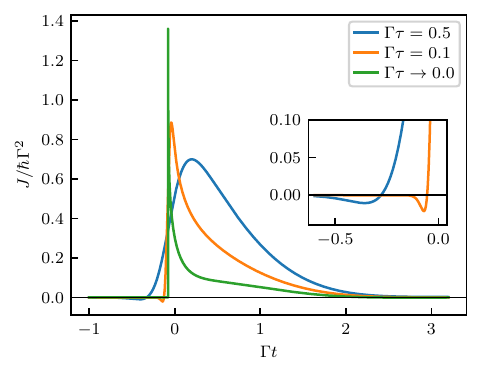}
\caption{Heat current for different pulse widths. We consider a Gaussian voltage pulse with charge  $\bar{n}=0.75$ and different widths. The temperature is zero, and the level position of the quantum dot is $\varepsilon_0=2\hbar\Gamma$.}
\label{fig:diffwidthheatcurrent}
\end{figure}

In Fig.~\ref{fig:diffepsheatcurrent}, we show the heat current for a Gaussian voltage pulse for different level positions of the quantum dot. The heat current stays positive when the quantum dot is on resonance. However, for other level positions, the heat current can take negative values, even at zero temperature. In Fig.~\ref{fig:diffwidthheatcurrent}, we show the heat current for different widths of the voltage pulse, with the level position tuned away from resonance. Here, we see how the negative heat currents are reduced as the pulse becomes narrower.

Next, we focus on short pulses. Similarly to the electric current, the heat current simplifies at zero temperature with the level position on resonance, and we find 
\begin{equation}\label{eq:heatshortresonant}
J(t)=\frac{\hbar\Gamma^2}{\pi}\sin^{2}(\pi \bar{n})\Theta(t)
\mathrm{E}_1(\Gamma t)
\end{equation}
In contrast to the electric current, which has a sinusoidal dependence on the injected charge, the heat current contains a square, such that the heat current does not turn negative. More generally, with a finite temperature and an arbitrary level position, the heat current reads
\begin{widetext}
\begin{equation}\label{eq:heatshortfiniteT}
J(t)=\varepsilon_0 I(t)/e
-\frac{\hbar\Gamma^2}{\pi}\sin(\pi \bar{n})\,\Theta(t)
\int_{t}^{\infty}du \frac{e^{-\Gamma u}}{u} \chi(u/\tau_\beta)
\sin(\varepsilon_0u/\hbar-\pi \bar{n}),
\end{equation}
\end{widetext}
which depends on both the injected charge and the level position in a more involved way.

For the transferred heat, we have
\begin{equation}
  Q =\frac{\hbar\Gamma^2}{\Omega} \sum_{n=-\infty}^\infty |\mathcal J_n|^2 \int dE\frac{E_n}{(E_n-\varepsilon_0)^2+ (\hbar \Gamma)^2}F_{n}(E),
\end{equation}
and by carrying out the integral, we can write it as
\begin{equation}
\begin{split}
   Q=&\varepsilon_0 N+\frac{\hbar\Gamma^2}{\Omega}\sum_{n=-\infty}^\infty|\mathcal J_n|^2 \\\times&\mathrm{Re} \bigg[
\psi \left(1/2+\tau_\beta(\Gamma+i(\varepsilon_0/\hbar-(\bar{n}+n)\Omega))/2\right)\\
&-\psi\left(1/2+\tau_\beta(\Gamma+i\varepsilon_0/\hbar)/2\right)
\bigg].
\end{split}
\end{equation}
This expression holds for any temperature, voltage shape, and level position of the quantum dot. 

\begin{figure}[!t]
    \centering
\includegraphics[width = \columnwidth]{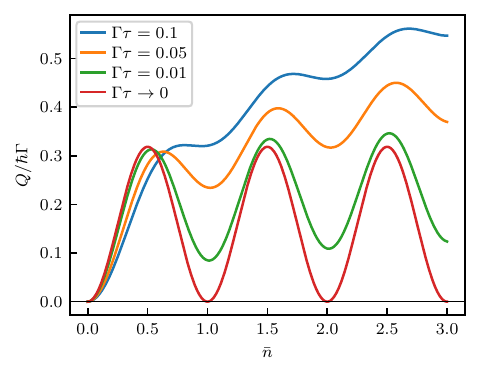}
\caption{Transferred heat with pulses of finite width. We show the transferred heat as a function of the injected charge for different widths of a Gaussian voltage pulse. The temperature is zero, and the quantum dot level is on resonance. }
\label{fig:diffwidthdcheatcurrent}
\end{figure}

In Fig.~\ref{fig:diffwidthdcheatcurrent}, we show the transferred heat as a function of the injected charge for Gaussian voltage pulses of different widths, with the quantum dot on resonance. For short pulses, the transferred heat exhibits a periodic dependence on the injected charge, vanishing at integer values and reaching maxima at half-integer values. As the pulse width increases, this oscillatory behavior becomes progressively less pronounced. The minima at integer injected charges are lifted, and the transferred heat develops a smoother dependence on the pulse amplitude. This illustrates how the finite duration of the voltage pulse modifies the energy transferred to the reservoir and washes out the periodic structure.

We now turn to short pulses. With the quantum dot level on resonance, we can follow similar steps used to obtain the transferred charge, and we then find
\begin{equation}\label{eq:heatfiniteresonance}
Q=\Gamma^{2}k_B T\sin^{2}(\pi \bar{n})\sum_{k=0}^\infty\frac{1}{\Gamma_k^{2}}\,
\frac{\sinh(2\pi\Gamma_k/\Omega)}{\sinh^2(\pi\Gamma_k/\Omega)+\sin^2(\pi \bar{n})} .
\end{equation}
This expression is the counterpart of the transferred charge in Eq.~\eqref{eq:Qfiniteresonance}. Moreover, we may write it as
\begin{equation}\label{eq:IJ}
Q=2\Gamma k_B T\sin^{2}(\pi \bar{n})
\mathrm{Re}\{(\varepsilon_0+i\hbar\Gamma)\Sigma\}/(\hbar\Omega^2)
\end{equation}
in terms of the sum in Eq.~(\ref{eq:Ssum}).
At zero temperature, the sum turns into an integral as in Eq.~(\ref{eq:Sint}), and assuming again that the period of the voltage is much longer
than the inverse tunneling rate, we find
\begin{equation}\label{eq:JT0wide}
Q=\frac{\hbar\Gamma}{\pi}\sin^{2}(\pi \bar n),
\end{equation}
which is independent of the level position of the quantum dot, unlike the transferred charge.

\begin{figure}[!t]
    \centering
\includegraphics[width = \columnwidth]{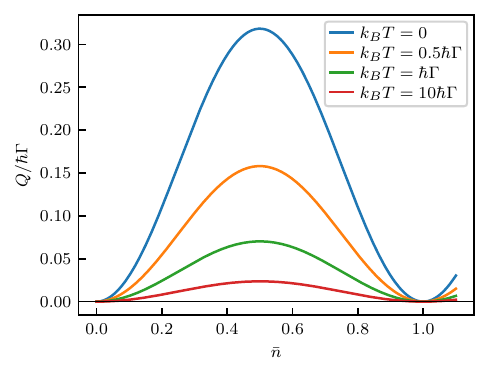}
\caption{Transferred heat at finite temperatures. We show the transferred heat as a function of the injected charge for a short voltage pulse and different temperatures. The quantum dot level is on resonance. }
\label{fig:difftempdcheatcurrent}
\end{figure}

In Fig.~\ref{fig:difftempdcheatcurrent}, we show the transferred heat as a function of the injected charge for a short voltage pulse. At zero temperature, the transferred heat remains non-negative, as expected from thermodynamic considerations. For integer values of the injected charge, the transferred heat vanishes, in analogy with the transferred charge. In contrast, at half-integer values of the injected charge, the heat reaches a maximum, even though the net transferred charge vanishes. This behavior can be understood from the equal contributions of electrons and holes for a resonant quantum dot at these values of injected charge, which cancel in the electric current. However, since electrons and holes both carry positive excitation energy, their contributions add in the heat current, resulting in a maximum at half-integer values of the injected charge.

\section{Interactions}
\label{sec:Int}

Finally, we turn to the effects of interactions on the quantum dot. To this end, we employ the hierarchical equations of motion (HEOM) technique, which is a numerically exact method for open quantum systems, which can treat interactions beyond the level of mean-field theory~\cite{Kumar2025}. The Hamiltonian of our setup reads 
\begin{equation}
    \hat H(t)
    =
    \hat H_{\mathrm{QD}} 
    + \sum_{\alpha=L,R} [\hat H_\alpha(t)+ \hat H_{T_\alpha}],
    \label{eq:Hamiltonian}
\end{equation}
where
\begin{equation}
    \hat H_{\mathrm{QD}}
    =
    \sum_{\sigma=\uparrow,\downarrow}
    \varepsilon_0 \hat d^\dagger_\sigma \hat d_\sigma
    + U \hat n_\uparrow \hat n_\downarrow,
    \label{eq:HQD}
\end{equation}
describes the quantum dot with onsite interaction $U$, and
\begin{equation}
    \hat H_\alpha(t)
    =
    \sum_{k\sigma}
    \left[\varepsilon_{k\alpha}-eV_\alpha(t)\right]
    \hat c^\dagger_{k\alpha\sigma}
    \hat c_{k\alpha\sigma},\,\,\alpha=L,R,
    \label{eq:Hleads}
\end{equation}
is the Hamiltonian of the electrodes. With the voltage applied to the left electrode, we have $V_L(t)=V(t)$ and $V_R(t)=0$. The tunnel coupling to the electrodes reads
\begin{equation}
    \hat H_{T_\alpha}
    =
    \sum_{k\sigma}
    \left(
    t_{k\alpha}
    \hat c^\dagger_{k\alpha\sigma}\hat d_\sigma
    + \mathrm{H.c.}
    \right),\,\,\alpha=L,R.
    \label{eq:HT}
\end{equation}

In the Floquet scattering theory, the electrons are assumed to be noninteracting, and the spin degree of freedom can then be accounted for by simply multiplying the currents by a factor of two. By contrast, since we now consider interactions between electrons on the quantum dot, we have to include the spin degree of freedom.

\begin{figure*}
\includegraphics{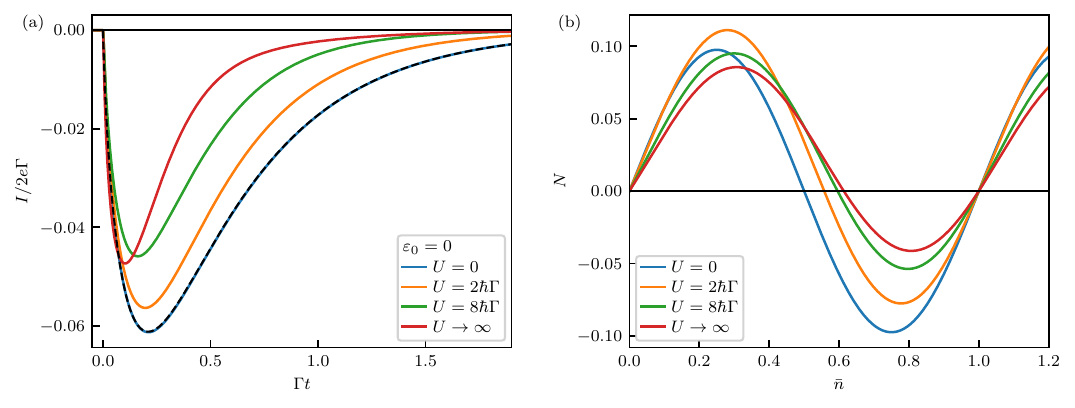}
\caption{
Time-dependent electric current and transferred charge for an interacting quantum dot.
(a) Time-dependent electric current for a short voltage pulse with injected charge $\bar n=0.75$. We show results for different interaction strengths. The dashed line is based on Floquet scattering theory. (b) Transferred charge as function of injected charge. Both the current and the transferred charge include both spin species. The quantum dot is on resonance, $\varepsilon_0=0$, and the temperature is $k_BT/\hbar\Gamma=2$.
}
\label{fig:Int1}
\end{figure*}

The time-dependent voltage can be transferred from the
Hamiltonian of the left electrode to the tunnel coupling by applying the
unitary transformation
\begin{equation}
    \hat U(t)
    =
    \exp\left[i\phi(t)\hat N_L\right],
    \label{eq:gauge_transformation}
\end{equation}
where the phase $\phi(t)$ is defined in Eq.~(\ref{eq:phiphase}), and
\begin{equation}
    \hat N_L
    =
    \sum_{k\sigma}
    \hat c^\dagger_{kL\sigma}\hat c_{kL\sigma}
\end{equation}
is the number operator of the left electrode. The
transformed Hamiltonian then becomes
\begin{equation}
\begin{split}    
    \hat H'(t)
    =&
    \hat U^\dagger(t)\hat H(t)\hat U(t)
    -i\hbar\hat U^\dagger(t)\partial_t\hat U(t)\\
    =& 
    \hat H_{\mathrm{QD}}
    + \sum_{\alpha=L,R}\left[\hat H_\alpha
    + \hat H'_{T_{\alpha}}(t)\right],
    \end{split}
    \label{eq:transformed_H}
\end{equation}
where the voltage has now been cancelled in the Hamiltonian of the electrodes, and the time dependence instead appears in the Hamiltonian of the left tunnel barrier,
\begin{equation}
    \hat H'_{T_{L}}(t)
    =
    \sum_{k\sigma}
    \left[
    t_{kL}e^{-i\phi(t)}
    \hat c^\dagger_{kL\sigma}\hat d_\sigma
    + \mathrm{H.c.}
    \right],
    \label{eq:gauged_tunneling}
\end{equation}
while the right one is unchanged, $\hat H'_{T_{R}}(t)=\hat H_{T_{R}}$.

We now use the hierarchical equations of motion
(HEOM) technique~\cite{Tanimura1989,Tanimura1990,Jin2008,Zheng2008,Zheng2009,TianChen2013,Cheng2015} and its implementation in QuTiP~\cite{Lambert2023,Lambert2026}. The central idea is to express the reservoir correlation functions as sums of exponentials and introduce a hierarchy of auxiliary density operators  that keep track of the memory effects associated with the electrodes. The resulting equations provide a systematic description of the dynamics of
the quantum dot, including interactions and non-Markovian dynamics~\cite{Tanimura1989,Tanimura1990,Jin2008}.

For the interacting quantum dot, the time-dependent voltage enters through the phase factor in the left tunnel coupling in
Eq.~(\ref{eq:gauged_tunneling}). This modifies the reservoir
correlation functions, which are the building blocks of HEOM. To see this, we introduce the reservoir operator
\begin{equation}
    \hat F_{\alpha\sigma}
    =
    \sum_k t_{k\alpha}^* \hat c_{k\alpha\sigma},
\end{equation}
so that the tunneling Hamiltonian can be written as
\begin{equation}
    \hat H'_{T_\alpha}(t)
    =
    \sum_{\sigma}
    \left[
    \hat F^\dagger_{\alpha\sigma}(t)\hat d_\sigma
    +
    \hat d^\dagger_\sigma \hat F_{\alpha\sigma}(t)
    \right],
\end{equation}
where the time-dependent reservoir operators are
\begin{equation}
    \hat F_{L\sigma}(t)=e^{i\phi(t)}\hat F_{L\sigma},
    \qquad
    \hat F_{R\sigma}(t)=\hat F_{R\sigma}.
\end{equation}
Here, the operators on the right-hand side are understood
to evolve under the Hamiltonians of the uncoupled electrodes. The reservoir correlation functions then become
\begin{equation}
    C_{L\sigma}^{(+)}(t,t')
    =
    \left\langle \hat F_{L\sigma}^\dagger(t)\hat F_{L\sigma}(t')\right\rangle
    =
    e^{-i[\phi(t)-\phi(t')]}
    C_{L\sigma,\mathrm{eq}}^{(+)}(t-t'),
    \label{eq:CLp}
\end{equation}
and
\begin{equation}
    C_{L\sigma}^{(-)}(t,t')
    =
    \left\langle \hat F_{L\sigma}(t)\hat F_{L\sigma}^\dagger(t')\right\rangle
    =
    e^{i[\phi(t)-\phi(t')]}C_{L\sigma,\mathrm{eq}}^{(-)}(t-t'),
    \label{eq:CLm}
\end{equation}
where the equilibrium correlation functions are evaluated
in the absence of the applied voltage. The corresponding
correlation functions of the right electrode remain the same.
Thus, the voltage drive makes the correlation
functions of the left electrode explicitly dependent on both time arguments,
rather than only on their difference. This time dependence accounts for the effect of the voltage pulse on the dynamics of the quantum dot.

\begin{figure*}
\includegraphics{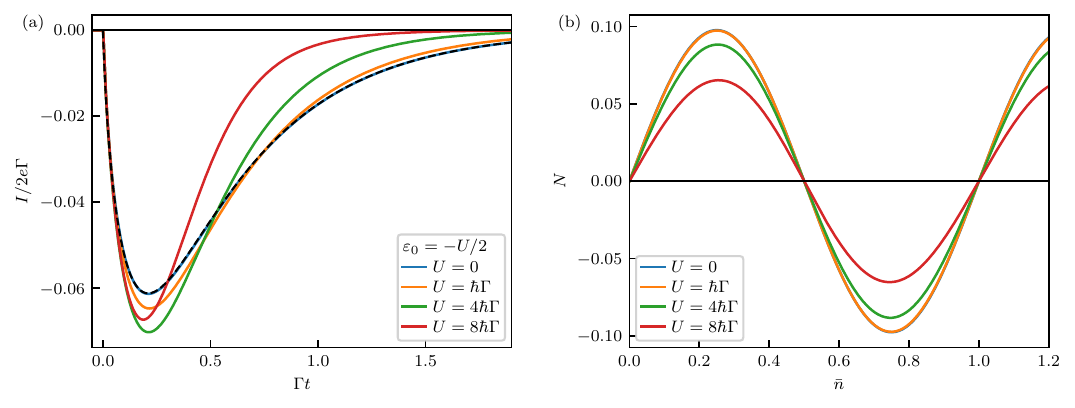}
\caption{
Time-dependent current and transferred charge for an interacting quantum dot
at the particle-hole symmetric point. 
(a) Time-dependent electric current for a short voltage
pulse with injected charge $\bar n=0.75$. The  particle-hole symmetric point is defined by the condition $2\varepsilon_0+U=0$. The dashed line is based on Floquet scattering theory.
(b) Transferred charge as a function of the injected charge. Both the current and the charge include both spin species. The temperature is $k_BT/\hbar\Gamma=2$.
}
\label{fig:Int2}
\end{figure*}

In practice, the equilibrium reservoir correlation functions
are represented as sums of exponential terms,
\begin{equation}
\label{eq:expsum}
    C_{\alpha\sigma,\mathrm{eq}}^{(\pm)}(\tau)
    =
    \sum_j c_{\alpha \sigma j}^{(\pm)}
    e^{-\nu_{\alpha\sigma j}^{(\pm)}\tau},
\end{equation}
where the coefficients $c_{\alpha \sigma j}^{(\pm)}$ and decay
parameters $\nu_{\alpha \sigma j}^{(\pm)}$ are determined by the temperature of the electrodes and their spectral densities, which we assume to be constant. For the left electrode, each term is multiplied by the corresponding
time-dependent phase factor in Eqs.~(\ref{eq:CLp}) and
(\ref{eq:CLm}). This approach makes it possible to incorporate the reservoir
memory into a hierarchy of coupled
equations for the reduced density operator and the auxiliary density operators. The hierarchy is truncated at a finite level to obtain a
numerically tractable set of equations. We use a  depth of 3 and up to 24 terms in the expansion above.

We solve the resulting equations using the HEOM
implementation in the QuTiP package~\cite{Lambert2026}. This
allows us to calculate the time-dependent dynamics of the
interacting quantum dot and, in particular, the transient
electric current in response to the applied voltage
pulses. 

In Fig.~\ref{fig:Int1}, we investigate the effect of Coulomb interactions, when the quantum dot level is aligned with the chemical potential of the electrodes. The time-dependent current following a short voltage pulse is shown in Fig.~\ref{fig:Int1}(a) for different interaction strengths. Technically, we implement infinitely strong interactions using constrained fermion operators, which exclude double-occupancy of the quantum dot~\cite{Baruah2026}. Also with interactions, the current becomes negative shortly after the pulse and subsequently relaxes towards zero. Although the interaction modifies the time-dependent current, the negative transient can be observed even with strong interactions. Figure~\ref{fig:Int1}(b) shows the corresponding charge transferred per pulse as a function of the injected charge. The transferred charge still exhibits an oscillatory dependence on the injected charge, with the interactions only slightly modifying the amplitude of the oscillations. These results confirm that the negative transient currents are not restricted to noninteracting systems, but can also occur for interacting electrons~\cite{Mazzella2026}.

In Fig.~\ref{fig:Int2}, we consider the particle-hole symmetric point, where the energy of the doubly occupied state vanishes, \(2\varepsilon_0+U=0\), and the level position is shifted as the interaction strength is increased. As shown in Fig.~\ref{fig:Int2}(a), the current again develops a pronounced negative transient following the voltage pulse. The negative current persists over the full range of interaction strengths with only slight changes to the time dependence. In fact, the influence of the interactions can to a large extent be compensated for by a shift of the level position. The corresponding transferred charge in Fig.~\ref{fig:Int2}(b) again displays an oscillatory dependence on the injected charge, as also seen in Fig.~\ref{fig:Int1}(b). Taken together, Figs.~\ref{fig:Int1} and~\ref{fig:Int2} indicate that negative transient currents are robust against strong Coulomb interactions.

\begin{figure}
\includegraphics{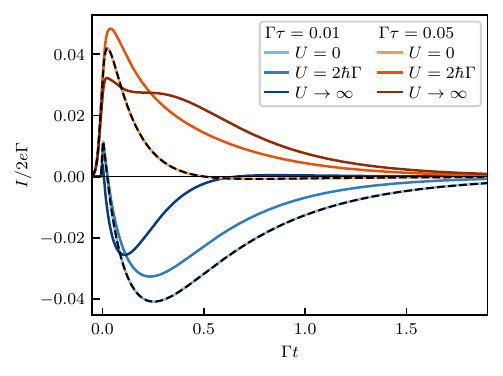}
\caption{
Time-dependent electric current for an interacting quantum dot following a Gaussian voltage pulse of finite width. The injected charge is $\bar n=0.75$, and the level of the quantum dot is on resonance. We show results for different interaction strengths, and the temperature is $k_BT/\hbar\Gamma=2$.  The dashed lines are based on Floquet scattering theory.
}
\label{fig:Int3}
\end{figure}

Finally, in Fig.~\ref{fig:Int3}, we consider Gaussian voltage pulses of finite widths and compare the resulting currents for noninteracting and strongly interacting quantum dots. As the pulse width decreases, the negative current becomes more pronounced, consistent with the enhanced role of quantum interference for shorter pulses. Coulomb interactions modify the temporal profile and magnitude of the negative current, but do not eliminate it. These results support the robustness of negative transient currents and show that they can arise for different pulse shapes and in the presence of interactions.

Table~\ref{tab:parameters} summarizes representative parameter values for realizing the predicted effects in a quantum dot device. For a tunneling rate in the gigahertz range, the relevant dwell times are a fraction of a nanosecond, while voltage pulses with durations ranging from a few to hundreds of picoseconds can access the short-pulse regime considered in this work. Temperatures below 100 mK and onsite interactions in the meV range are also within experimentally relevant ranges. These estimates suggest that the required timescales and energy scales are accessible with existing quantum-dot technology, providing a realistic parameter regime for observing negative currents.

As we have seen in this section, interactions do not drastically affect the occurrence of negative currents. As such, we expect that our results based on Floquet scattering theory may be observable in future experiments. To provide realistic parameter values for the negative currents in Fig.~\ref{fig:setup}(b), we can take a tunnel coupling of $\Gamma = 5\times 10^{9}$ s$^{-1}$, a pulse width of $\tau=20$ ps, and a temperature of $T=20$ mK. With those values, we have $\Gamma \tau =0.1$ and $k_BT/\hbar\Gamma \simeq 0.5$, corresponding to the green curve in Fig.~\ref{fig:setup}(b), which displays negative transient currents. Finally, it is worth keeping in mind that the quantum dot may have additional levels, which so far have been excluded. To arrive at the Breit-Wigner formula for the transmission through a single quantum dot, we assumed that the time to travel from one barrier to the other tends to zero. That corresponds to a diverging level spacing, which allowed us to exclude higher-energy levels of the quantum dot. However, when considering increasingly shorter pulses and eventually letting the pulse width approach zero, electrons get highly excited, and higher-lying levels could become important for the transmission of electrons through the quantum dot.

\section{Conclusions and outlook}
\label{sec:conc}

We have investigated the time-dependent currents through a quantum dot driven by ultrashort voltage pulses. We have developed an analytical theory that explains how the electric current can become negative, even when the applied voltage pulse is positive. The underlying mechanism is quantum interference between scattering amplitudes associated with different times spent by electrons on the quantum dot. Our results provide an analytical understanding of the negative currents recently predicted for quantum dots and establish a direct connection between the internal dynamics of the scatterer and the time-dependent transport response.

We have derived analytical expressions for the time-dependent electric current and the charge transferred per pulse, and we have explored their dependence on the  injected charge, temperature, and level position of the quantum dot. We find that the negative currents are most pronounced for ultrashort pulses and are progressively suppressed as the temperature increases. The transferred charge exhibits an oscillatory dependence on the injected charge, reflecting the coherent nature of the transport process. Using Wigner functions, we have visualized the electron and hole excitations generated by the voltage pulse and their evolution through the quantum dot. This provides a complementary picture of the interference effects underlying the transient current.

An important distinction emerges when considering energy transport. While the transient electric current can become negative, the transferred heat remains positive. This difference reflects the fact that electrons and holes contribute with opposite signs to the electric current but both carry positive excitation energy. In particular, the electric current can vanish even though a finite amount of heat is transferred. As such, our results  demonstrate that charge and heat currents can exhibit qualitatively different behavior, and that negative electric currents do not imply negative transferred heat.

Finally, we have investigated the role of Coulomb interactions using the hierarchical equations of motion approach. Our calculations show that negative  currents can persist in the presence of interactions, indicating that the interference mechanism is not restricted to noninteracting electrons. This suggests that the phenomenon may be observable in realistic devices, where electron interactions may influence the transport dynamics.

\begin{table}[t!]
\centering
\begin{tabular}{|c|c|c|c|}
\hline
Parameter & Symbol & Typical values & Relative to $\hbar\Gamma$\\
\hline
Tunneling rate & $\Gamma$ & $5\times 10^{9}$ s$^{-1}$ &  3.3 $\mu$eV \\
\hline
Pulse width & $\tau$ & 2--200 ps & $\Gamma \tau =  0.01$--1\\
\hline
Temperature & $T$ & 75 mK & $k_BT/\hbar\Gamma \simeq 2$ \\
\hline
Interaction & $U$ & 1 meV & $U/\hbar\Gamma \simeq 3\times 10^2$ \\
\hline
\end{tabular}
\caption{Realistic parameter values for a quantum dot.}
\label{tab:parameters}
\end{table}

Looking ahead, it would be interesting to explore these effects in experiments on quantum dots driven by ultrashort voltage pulses. The relevant timescales are set by the tunneling rate, and reaching the regime where the pulse duration is comparable to or shorter than the dwell time of the quantum dot is essential for observing pronounced current reversals. An important direction for future work is to investigate how the effects are modified by more complex dot geometries, multiple energy levels, and coupling to additional electronic degrees of freedom. It would also be interesting to investigate the full counting statistics of charge and heat transfer as well as the correlations between successive pulses. More generally, the ability to control and probe transient currents on timescales comparable to the internal dynamics of a quantum conductor opens new opportunities for investigating quantum interference and nonequilibrium transport beyond the conventional steady-state regime. We are hopeful that some of the predictions presented here may be experimentally observed in the near future.

\section*{Acknowledgements}
\label{sec:ack}
We thank C.~Bäuerle, K.~Funo, N.~Lambert, D.~Morr, M.~V.~Moskalets, I.~Safi,  and X.~Waintal for useful discussions and acknowledge the support from the Finnish Doctoral School in Quantum Science and Technology, the Nokia Industrial Doctoral School in Quantum Technology, 
the Research Council of Finland through the Finnish Quantum Flagship, and the computational resources provided by the Aalto Science-IT project. This article is based upon work from COST Action ``Many-body Open Quantum Systems" (QOpen) CA24109, supported by the European Cooperation in Science and Technology.

\section*{Data availability and AI}
\label{sec:data}

The codes that support the findings of this article are openly available~\cite{GitHub:2026}. During the preparation of this manuscript, we used ChatGPT-Sol 6.1 and Claude Opus 5.5 to assist with language editing, improving the clarity of the presentation, and carrying out analytical calculations and checks of intermediate results. We critically reviewed all AI-assisted calculations and suggestions and independently verified the results. We take full responsibility for the scientific content, calculations, and conclusions presented in the manuscript.

%\bibliography{bibliography}

%

\end{document}